\documentclass[pre,reprint,amsmath,amssymb]{revtex4-2}
\usepackage{amsfonts}
\usepackage{graphicx}
\DeclareGraphicsExtensions{.pdf,.png}
\newcommand{\ket}[1]{|{#1}\rangle}
\newcommand{\bra}[1]{\langle{#1}|}
\usepackage[colorlinks=true,linkcolor=blue,citecolor=red,urlcolor=magenta]{hyperref}

\newcommand{\avg}[1]{\langle #1\rangle}
\newcommand{\up}{\uparrow}
\newcommand{\dn}{\downarrow}
\newcommand{\CV}{\mathrm{CV}}
\newcommand{\Tr}{\mathrm{Tr}}
\newcommand{\e}{\mathrm{e}}
\newcommand{\rmi}{\mathrm{i}}
\newcommand{\rmd}{\mathrm{d}}
\newcommand{\sgn}{\mathrm{sgn}}
\newcommand{\Qb}{\bar Q}
\newcommand{\cE}{\mathcal{E}}
\newcommand{\cL}{\mathcal{L}}
\newcommand{\cM}{\mathcal{M}}
\newcommand{\zopt}{\zeta_{\mathrm{opt}}}
\begin{document}


\title{When does stochastic resetting speed up a discrete-time quantum walk?}

\author{Jan W{\'o}jcik}
\affiliation{Institute of Theoretical Physics and Astrophysics, University of Gda{\'n}sk, 80-308 Gda{\'n}sk, Poland}

\date{\today}


\begin{abstract}
Recently it was shown that stochastic resetting can shorten the mean hitting time of a quantum walk even when the reset never brings the walker closer to the target. Here, we ask for which parameters this happens. We study a discrete-time quantum walk on a ring monitored by a single imperfect detector, which checks the walker after each step only with some probability. Analogously to classical restart, a weak reset lowers the mean hitting time if and only if the relative fluctuations of the hitting time exceed a threshold set by its mean. We compute the map of this criterion exactly in the plane of the coin angle and the detector efficiency, and we show that every edge of the map is a solvable limit. For the ballistic walk, reset always hurts. For rare checks, the walker dephases, the problem becomes a classical Markov chain, and nearly dark combinations of degenerate modes make reset helpful at every nonzero coin angle in all but the smallest ring. The two limits combine into a closed-form boundary of the region in which reset hurts. For the perfect detector this boundary is set by slow standing waves of a massive Dirac particle between absorbing ends, and near the reflecting coin the mean hitting time splits into a search cost and a Zeno cost, which separates two regions in which reset helps in small rings. Resetting thus helps whenever the hitting-time distribution is broader than an exponential, and the map tells which coins and detectors produce such a distribution.
\end{abstract}

\maketitle


\section{Introduction}
Studying dynamical or transport properties of a particle in a given system should, from a pragmatic point of view, first answer the question of how much time we need to wait for the measurement apparatus to detect the particle, if the particle starts at a given position and the apparatus is set at another. In classical stochastic systems, this fundamental property is often referred to as the mean hitting time (MHT), first-passage time, or first-detection time. It is usually shown in contrast to the survival time, which is the time during which the particle is not detected by the measurement setup. This information is important for several reasons, one of which is the average search time in this system. So if the task is for the particle to reach some destination, we need to minimize the MHT. To do this, Evans and Majumdar~\cite{Evans2011} proposed an unintuitive mechanism, i.e., stochastic resetting~\cite{Evans2020}. During the search, with a given probability, the searcher or the particle is reset to the initial position or state and starts the dynamics again. A small reset rate shortens the mean hitting time whenever the fluctuations of the search time are large enough~\cite{Reuveni2016,Pal2017}, and resetting has been realized experimentally with colloidal particles in optical traps~\cite{TalFriedman2020,Besga2020}.

To much surprise, the mechanism of randomly starting again can, in many systems, decrease the MHT. This is easy to see in the example of a one-dimensional chain in which a particle performs a random walk. Let the particle start at position $x_0$ and wander off until it arrives at position $x_d$. Now, because the chain is infinite, it is easy to show that the MHT diverges as well. Here resetting acts as a cut-off mechanism: it adds weight zero to those trajectories that wander off to infinity, making the MHT finite and thus reducing it.

Quantum walks~\cite{Aharonov1993,Kempe2003} are the quantum counterparts of random walks. They serve as models of quantum transport and as a primitive of quantum search~\cite{Shenvi2003} and universal quantum computation~\cite{Childs2009}, and they have been realized with trapped ions~\cite{Schmitz2009,Zaehringer2010}, neutral atoms in optical lattices~\cite{Karski2009}, nuclear magnetic resonance~\cite{Du2003,Ryan2005} and photons~\cite{Perets2008,Regensburger2011,Crespi2013,Cardano2015}. The time at which a quantum walker is first detected depends on how often and how reliably it is measured, and its theory under repeated measurements is well developed~\cite{Krovi2006,Kempe2005,Friedman2017,Friedman2017b,Thiel2018,Thiel2020}. First hitting times of monitored walks have also been measured on quantum computers~\cite{Wang2024,Yin2025PNAS}.

Stochastic resetting has also been extended to quantum systems~\cite{Mukherjee2018,Rose2018,Perfetto2021,Kulkarni2023,Solanki2025,Carollo2026,deMauro2026}, and stochastic resets combined with mid-circuit measurements have recently been implemented on a superconducting quantum processor~\cite{Murauer2026}. For quantum walks it was shown that restart can reduce the MHT, both at fixed times~\cite{Yin2023,Yin2024,Shukla2025,Roy2025} and at random times~\cite{Yin2023,Chatterjee2024}; see also Refs.~\cite{Yin2025PNAS,King2026,Das2026,Qiao2026}. Moreover, in quantum systems, it was observed that stochastic reset reduces the MHT in systems for which classical intuition would suggest that reset should instead only increase the MHT. In particular, it was shown for a one-dimensional discrete-time quantum walk on a line this time with two detectors and the initial position placed symmetrically between them, that reset decreases the MHT~\cite{Chelminiak2025,Wojcik2026}. However, this is unexplainable with classical intuition, because a reset from any vertex on this line never decreases the distance from the particle to the detector. The previous example of an infinite chain was such that a reset from far away from the initial position and the detector was instrumental because it decreased the distance by bringing the particle back to the initial position. Here no such thing occurs.

The advantage rests on an additional quantum resource: in Refs.~\cite{Chelminiak2025,Wojcik2026} it was traced to the redistribution of quasi-momenta by the reset, which relies on the coherence of the walker. The detectors make the evolution of the particle nonunitary. Thus the particle loses coherence, which shifts the particle from the usual ballistic transport toward diffusive transport, slowing the particle down. Further, some of the quasi-momenta have a higher probability of being detected than others; thus they get absorbed quickly, leaving the particle in a state that has an overall low probability of detection, resulting in a long MHT. Besides the unfavorable positioning of the particle, what reset does is redistribute the quasi-momenta of the particle because of the Heisenberg uncertainty principle, restoring the fast-absorbed quasi-momenta. Thus, for a walker that starts on a position that is furthest from the detector, the reset can be advantageous only in quantum systems.

To characterize this advantage we need to know how far it extends in the parameter space of the walk and what controls it. In this work, we answer both questions for a discrete-time quantum walk on a ring monitored by a single imperfect detector, which checks the walker after each step with some probability. Analogously to the classical restart criterion~\cite{Reuveni2016,Pal2017,Bonomo2021}, a small reset probability lowers the MHT if and only if the relative fluctuations of the hitting time exceed a threshold set by its mean, so the problem is to locate the sign change of a single function of the coin angle and the detector efficiency. We compute this phase map and explain its features. We show that reset never helps for the ballistic walk, and that for rare checks the walk dephases into a classical Markov chain whose fluctuations make reset helpful at every nonzero coin angle, except in the smallest ring. Combining the two limits, we obtain a closed-form phase boundary near the ballistic walk, with two regimes set by the number of checks per circuit. For the perfect detector we derive the boundary for large rings from the slow standing waves of a massive Dirac particle in an absorbing box. Finally, near the reflecting coin we show that, as for random probing of a continuous-time walk~\cite{Kessler2021}, the MHT is the sum of a search cost and a Zeno cost, which explains why the region in which reset helps splits in two for small rings.

The paper is organized as follows. In Sec.~\ref{sec:model}, we define the model, the reset protocol, and the criterion that decides whether reset helps. Section~\ref{sec:maps} presents the phase maps and lists the features that need an explanation. Sections~\ref{sec:ballistic}--\ref{sec:corner} go around the map: the ballistic edge (Sec.~\ref{sec:ballistic}), the weak-monitoring edge (Sec.~\ref{sec:weak}), the small-angle phase boundary that follows from these two (Sec.~\ref{sec:boundary}), the perfect-detector edge (Sec.~\ref{sec:line}) and the reflecting edge (Sec.~\ref{sec:corner}). Section~\ref{sec:discussion} summarizes the results. Technical details are collected in the appendix.

\section{Model}\label{sec:model}

The walker lives on a ring of sites $x\in\{0,1,\dots,N-1\}$, with $N$ even, and has an additional internal degree of freedom, a two-dimensional ``coin'' with basis states $\ket{\up}$ and $\ket{\dn}$. The evolution is discrete, $\rho_t = U^t\rho_0 (U^t)^\dagger$, and governed by the unitary operator
\begin{equation}
U=S\,\big( I_{N}\otimes C(\theta)\big),
\label{eq:U}
\end{equation}
which consists of two sequential operations. The coin operator $C$ acts on the internal degree of freedom of the particle and can be written as
\begin{equation}
C(\theta)= \begin{pmatrix}\cos\theta&-\sin\theta\\ \sin\theta&\cos\theta\end{pmatrix},
\end{equation}
and the step operator $S$ shifts the particle depending on the internal degree of freedom,
\begin{equation}
S\ket{x,\up}=\ket{x+1,\up},\quad  S\ket{x,\dn}=\ket{x-1,\dn}.
\end{equation}
The coin operator is a rotation about the $y$ axis of the Bloch sphere by the angle $2\theta$, $C = \e^{-\rmi\theta\sigma_y}$, where $\sigma_y$ is the Pauli matrix; we call $\theta\in[0,\pi/2]$ the coin angle. For $\theta=0$ the coin is the identity and a walker that starts in $\ket{\up}$ runs ballistically to the right. For $\theta=\pi/2$ the coin reverses the direction at every step and the walker oscillates between two neighboring sites. Throughout the paper, we assume the initial state to be
\begin{equation}
\rho_0=\ket{0,\up}\bra{0,\up}.
\end{equation}

We aim to obtain the mean hitting time to a given site. To this end we break the unitarity of the evolution by introducing a single detector at the antipode of the starting site, $x_d=N/2\equiv d$. We call $d$ the detector distance. The detector is described by the following projection
\begin{equation}
P=\ket{x_d}\bra{x_d}\otimes I_2.
\end{equation}
Additionally, we allow the detector to be imperfect. After each step the detector will perform projective measurement with probability $\eta$. We call $\eta$ the detector efficiency and we call a measurement that actually takes place a check. A check either finds the walker, which ends the experiment, or gives a null outcome, which projects the state with $W = I_{2N}-P$. The single step of evolution of the (unnormalized) state conditioned on the walker not being detected is given by
\begin{equation}
\Phi_\eta(\rho)=(1-\eta)\,U\rho\,U^\dagger+\eta\,W U\rho\,U^\dagger W .
\label{eq:Phi}
\end{equation}
The trace of the evolved state is the probability that the walker survived $t$ steps undetected,
\begin{equation}
S_t=\Tr\,\big[\Phi_\eta^{\,t}(\rho_0)\big],\qquad S_0=1,
\end{equation}
and $F_t=S_{t-1}-S_t$ is the probability that the walker is detected exactly at step $t$. The hitting time $T$ is the random variable distributed according to $F_t$. Its first two moments follow from the survival probability alone,
\begin{equation}
\avg{T}=\sum_{t\ge1}tF_t=\sum_{t\ge0}S_t,\
\avg{T^2}=\sum_{t\ge1}t^2F_t=\sum_{t\ge0}(2t+1)\,S_t .
\label{eq:moments}
\end{equation}
Here $\avg{f(T)}\equiv\sum_{t\ge1}f(t)F_t$ denotes the average over the first-detection distribution (not a quantum expectation value) and $\avg{n}$, $\avg{\tau}$ below are defined analogously. The mean $\avg{T}$ is the MHT. In later parts of the manuscript, we will also use the relative size of the fluctuations, which is measured by the squared coefficient of variation
\begin{equation}
\CV^2=\frac{\avg{T^2}-\avg{T}^2}{\avg{T}^2}.
\label{eq:CV}
\end{equation}
Because trace and $\Phi_\eta$ are linear, the sums in Eq.~\eqref{eq:moments} can be rewritten in the form of geometric series
of a superoperator and then can be evaluated exactly from its resolvent, as is standard
in first-detection problems (see, e.g.,~\cite{Friedman2017}). Explicitly, $\avg{T}=\Tr[(I_{2N}-\Phi_\eta)^{-1}\rho_0]$ and $\avg{T^2}=\Tr[(2(I_{2N}-\Phi_\eta)^{-2}-(I_{2N}-\Phi_\eta)^{-1})\rho_0]$, which we evaluate by a sparse LU factorization of the $(2N)^2$-dimensional linear map $1-\Phi_\eta$.

The parameter $\eta$ connects two well-defined problems. For $\eta=1$ every passage through $x_d$ is checked, so the walker never gets past the detector, which is the setup of~\cite{Chelminiak2025,Wojcik2026}. In the opposite limit $\eta\to0$ the walker circulates around the ring and is checked rarely.

We use the reset protocol of~\cite{Chelminiak2025,Wojcik2026}. At every time step, with probability $p$, the state of the walker is reset to $\rho_0$. With probability $1-p$ the walker makes an ordinary step. Because each reset returns the walker to the same state, the restarted process is a renewal process~\cite{Chechkin2018}, and its MHT can be expressed by the survival probabilities $S_t$ of the reset-free walk alone. To see this, denote by $\avg{T}(p)$ the MHT with reset. The probability that the walker reaches its $(t+1)$-th time step without a reset and without a detection is $(1-p)^tS_t$. Each time step that is reached costs one unit of time, and with probability $p$ this step is a reset, after which the whole process starts anew. Hence $\avg{T}(p)=\tilde S+p\,\tilde S\,\avg{T}(p)$, or
\begin{equation}
\avg{T}(p)=\frac{\tilde S}{1-p\,\tilde S},\qquad \tilde S=\sum_{t\ge0}(1-p)^tS_t .
\label{eq:Tp}
\end{equation}
In this protocol a reset takes the place of an ordinary step: it costs one unit of time, and no detection can occur during it.
To decide whether a weak reset helps, we expand Eq.~\eqref{eq:Tp} in $p$. With $\tilde S=\avg{T}-p\,(\avg{T^2}-\avg{T})/2+O(p^2)$, which follows from Eq.~\eqref{eq:moments}, we find
\begin{equation}
\avg{T}(p)=\avg{T}+s_1p+O(p^2),\ s_1=-\frac{\avg{T}^2}{2}\,s,
\label{eq:expansion}
\end{equation}
where
\begin{equation}
s\equiv\CV^2-1-\frac{1}{\avg{T}} .
\label{eq:s}
\end{equation}
A small reset probability lowers the MHT if and only if $s>0$. It is the analog, for our protocol, of the restart criterion~\cite{Reuveni2016,Pal2017} in its discrete-time form~\cite{Bonomo2021}, and we call $s$ the criterion function. If instead the reset were applied after an ordinary step and its check, the criterion would read $s'=\CV^2-1+1/\avg{T}=s+2/\avg{T}$. The two criteria agree wherever $\avg{T}$ is large, and they differ only near the lower left corner of the map (Sec.~\ref{sec:boundary}), where $s$ itself is of order $1/\avg{T}$. In what follows we say that reset helps where $s>0$ and that it hurts (it increases the MHT) where $s<0$; where $s<0$ we found numerically, on a grid of values of $p$, that no finite $p$ lowers the MHT either. We call the sign regions of $s$ phases; no thermodynamic transition is implied. The phase boundary is the line $s(\theta,\eta,N)=0$.
\section{Results}\label{sec:maps}

\begin{figure*}[t]
\centering
\includegraphics[width=\textwidth]{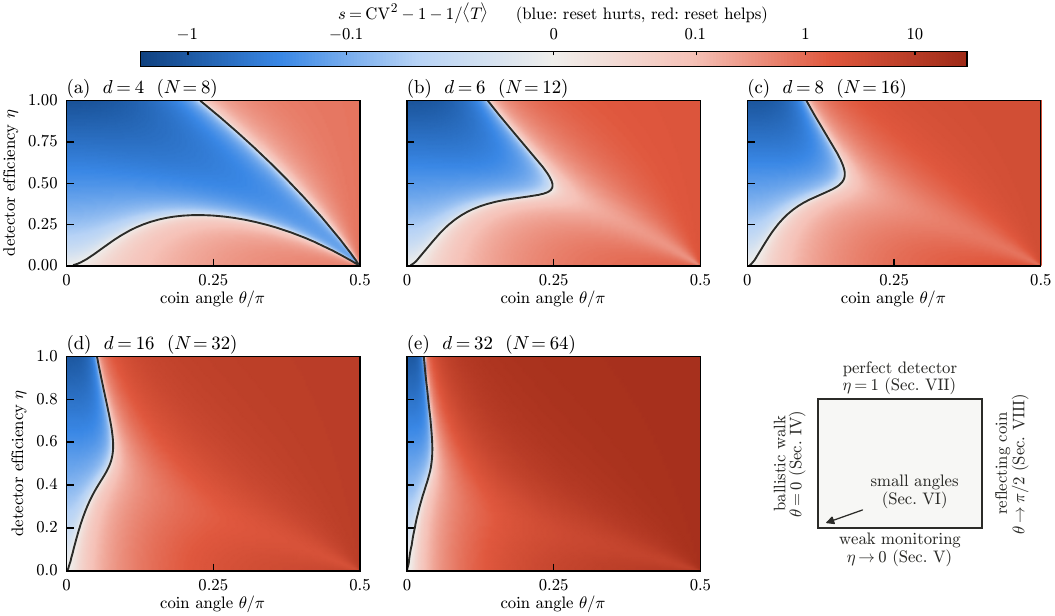}
\caption{Phase maps of the reset criterion. (a)--(e) Criterion function $s=\CV^2-1-1/\avg{T}$, Eq.~\eqref{eq:s}, in the plane of coin angle $\theta$ and detector efficiency $\eta$ for detector distances $d=N/2=4,6,8,16$ and $32$. Reset helps where $s>0$ (red) and hurts where $s<0$ (blue). The color scale is linear for $|s|<0.01$ and logarithmic beyond; the black line is the phase boundary $s=0$. Each map is computed exactly on a grid of at least $96\times76$ points; here and in all other figures the data come from the exact solver, without sampling. The last panel is a guide to the paper: each edge of the map is a solvable limit.}
\label{fig:maps}
\end{figure*}

Figure~\ref{fig:maps} shows the criterion function $s$ in the $(\theta,\eta)$ plane for five detector distances, $d=4,6,8,16$ and $32$, i.e., for rings of $N=8,12,16,32$ and $64$ sites respectively. Red marks the region in which reset helps, blue the region in which it hurts, and the black line is the phase boundary $s=0$. One clearly sees that, except for the smallest ring, reset helps in most of the plane. The exceptions, however, are organized in a nontrivial way, and they change with the size of the ring. We list the features this article aims to explain.

\begin{enumerate}
\item[(i)] For $\theta=0$ reset hurts at every efficiency.
\item[(ii)] For $\eta\to0$ and $N\ge8$ reset helps at every coin angle $\theta>0$. The phase boundary starts at the corner $\theta\to0$, $\eta\to0$.
\item[(iii)]  For $N\ge10$ the region in which reset hurts is a single region attached to the left edge of the map, and it shrinks toward small angles as $N$ grows. Its width first grows with $\eta$, and then shrinks again toward the perfect detector. We call this region the fin and its widest part the nose.
\item[(iv)]  For $N=8$ there exist two separate regions of parameters where reset is advantageous.
\end{enumerate}

Each edge of the map is a solvable limit, and each of these observations belongs to one of the edges; the interior, and in particular the nose of the fin, interpolates between them. At the left edge the walk is ballistic and the hitting time is a classical random variable (Sec.~\ref{sec:ballistic}). At the bottom edge the walker dephases between rare checks, and the detection problem becomes a classical Markov chain over the eigenmodes of the walk (Sec.~\ref{sec:weak}). The two solutions together give the shape near the lower left corner (Sec.~\ref{sec:boundary}). At the top edge the ring is a line with absorbing ends, and for small angles the walk is a massive Dirac particle in a box (Sec.~\ref{sec:line}). Finally, near the right edge the walk is slow, and the detector acts as a random projective probe of a tight-binding particle (Sec.~\ref{sec:corner}). We discuss these limits one by one.

\section{Left edge: the ballistic walk}\label{sec:ballistic}

For $\theta=0$ the coin operator is just the identity operator and thus a walker that starts in $\ket{\up}$ always moves one site to the right. It arrives at the detector for the first time at $t=N/2$ and returns to it every $N$ steps. Each passage is checked with probability $\eta$. The hitting time is therefore
\begin{equation}
T=\frac N2+NK,\quad \Pr(K=k)=\eta\,(1-\eta)^k,
\label{eq:Tball}
\end{equation}
where $K$ is the number of passages during which the detector was not switched on. From $\avg{K}=(1-\eta)/\eta$ and $\mathrm{Var}(K)=(1-\eta)/\eta^2$ we obtain
\begin{equation}
\avg{T}=\frac N\eta-\frac N2,\quad \CV^2=\frac{4(1-\eta)}{(2-\eta)^2}.
\label{eq:ballmoments}
\end{equation}
Inserting Eq.~\eqref{eq:ballmoments} into the criterion, Eq.~\eqref{eq:s}, we find
\begin{equation}
s_0(\eta,N)\equiv s(0,\eta,N)=-\frac{\eta^2}{(2-\eta)^2}-\frac{2\eta}{N(2-\eta)}<0 .
\label{eq:s0}
\end{equation}
Thus reset always hurts at $\theta=0$.

\section{Bottom edge: weak monitoring}\label{sec:weak}

For $\theta\neq0$ the detector is switched on very rarely, $\eta\to0$. A sketch of the solution is as follows. Between any two checks the walker evolves freely for a random but long time. Such an evolution preserves the populations of the eigenstates of the walk but scrambles their relative phases. At the moment of a check the walker is therefore described by a mixture of eigenstates and not by their superposition, and the detection becomes a classical random process. A similar averaging over random waiting times was used for continuous-time walks under random probing in Ref.~\cite{Kessler2021}.

\subsection{Dephasing between the checks}
In the basis of quasi-momentum states $\ket{k}=\frac{1}{\sqrt{N}}\sum_x\e^{\rmi kx}\ket{x}$, with $k=2\pi j/N$ and $j=0,\dots,N-1$, the evolution operator is given by $U(k)=\mathrm{diag}(\e^{-\rmi k},\e^{\rmi k})\,C(\theta)$. Its eigenvalues are $\e^{\mp\rmi\omega(k)}$, where the quasi-energy $\omega(k)$ is given by
\begin{equation}
\cos\omega(k)=\cos\theta\,\cos k .
\label{eq:dispersion}
\end{equation}
There are thus two bands, which we label by $\pm$, with the eigenvectors $\ket{k,\pm}=\ket{k}\otimes\ket{\chi_\pm(k)}$, where the coin state $\ket{\chi_\pm(k)}$ is the eigenvector of $U(k)$, $U(k)\ket{\chi_\pm(k)}=\e^{\mp\rmi\omega(k)}\ket{\chi_\pm(k)}$. Since $\omega(k)=\omega(-k)$, the states $\ket{k,\pm}$ and $\ket{-k,\pm}$ are degenerate. For $0<\theta<\pi/2$ there are no other degeneracies. The eigenspaces of $U$ are therefore two-dimensional, spanned by such a pair, except for $k=0$ and $k=\pi$, where they are one-dimensional.

Consider now two eigenstates with quasi-energies $\omega$ and $\omega'$. After $t$ free steps the coherence between them, i.e., the corresponding off-diagonal element of the density matrix, is multiplied by $\e^{-\rmi(\omega-\omega')t}$. The number of steps $t$ between two consecutive checks is random, $\Pr(t)=\eta(1-\eta)^{t-1}$, with the mean $1/\eta$. Averaging the phase factor over $t$ we get
\begin{equation}
\sum_{t\ge1}\eta\,(1-\eta)^{t-1}\,\e^{-\rmi(\omega-\omega')t}
 \xrightarrow[\eta\to0]{}\;
\begin{cases}1,&\omega=\omega',\\ 0,&\omega\neq\omega'.\end{cases}
\label{eq:dephasing}
\end{equation}
This requires $\eta$ to be small compared with distances between quasi-energies. Between neighboring quasi-momenta near the band edges $k=0$ and $k=\pi$ these are of order $1/N^2$ ($\simeq12/N^2$ at $\theta\simeq1$); for $\theta\lesssim2/N$ the smallest gap is the splitting $2\theta$ at $k=0$, and close to $\theta=\pi/2$ the gaps shrink as $2\pi^2(\pi/2-\theta)/N^2$, which is why the reflecting edge is treated separately in Sec.~\ref{sec:corner}.
For rare checks the coherences between states of different quasi-energy are thus erased, while everything inside one eigenspace, including the coherence between $\ket{k,\pm}$ and $\ket{-k,\pm}$, survives. The dephasing is therefore only partial, unlike the decoherence that makes a quantum walk classical~\cite{Kendon2007,Broome2010}. We denote by $\Pi$ the map that removes all matrix elements of a density matrix between different eigenspaces of $U$ and leaves the rest unchanged, $\Pi(\rho)=\sum_l\Pi_l\rho\,\Pi_l$, with $\Pi_l$ the projector onto the $l$-th eigenspace of $U$.

A check which does not find the walker projects the state with $W$. One round, consisting of a null check followed by the free evolution until the next check, therefore changes the unnormalized state $\sigma$ of the walker as
\begin{equation}
\cE(\sigma)=\Pi\,(W\sigma W) .
\label{eq:E}
\end{equation}
The walker starts in $\rho_0$ and evolves freely until the first check, so the first check is made on the state $\Pi(\rho_0)$. Let $n$ be the number of checks that are needed to detect the walker. The probability that the first $m$ checks fail is then
\begin{equation}
\Pr(n>m)=\Tr\,\cE^m(\Pi(\rho_0)) .
\label{eq:Pn}
\end{equation}
The detection has become a classical Markov chain over the eigenspaces of the walk, with $\cE$ as its transition operator.

\subsection{From the number of checks to the hitting time}

The hitting time is the sum of the waiting times before each of the $n$ checks, $T=t_1+t_2+\dots+t_n$. Two simplifications occur for $\eta\to0$. First, by Eq.~\eqref{eq:dephasing}, the outcome of a check no longer depends on how long the walker waited for it, so the waiting times are independent of each other and of $n$. Second, a geometric variable with a small parameter $\eta$ is, after the rescaling $\eta t_i$, an exponential variable with unit mean and unit variance. For a sum of a random number $n$ of independent terms the mean is $\avg{T}=\avg{n}\avg{t}$ and the variance is $\mathrm{Var}(T)=\avg{n}\,\mathrm{Var}(t)+\mathrm{Var}(n)\,\avg{t}^2$. With $\avg{t}=1/\eta$ and $\mathrm{Var}(t)=1/\eta^2$ this gives
\begin{equation}
\eta\avg{T}\to\avg{n},\qquad
\CV^2\to\frac{\avg{n^2}-\avg{n}^2}{\avg{n}^2}+\frac1{\avg{n}} .
\label{eq:randomsum}
\end{equation}
The first term of $CV^2$ is the relative variance of the number of checks, and the second one comes from the randomness of the waiting times. It remains to find the first two moments of $n$.

\subsection{From arrival to return}

Two symmetries simplify the analysis. First, the translation by $N/2$ sites commutes with $U$ and multiplies both $\ket{k,\pm}$ and $\ket{-k,\pm}$ by the same phase $(-1)^j$ (where $j= kN/2\pi$). It is therefore proportional to the identity on every eigenspace. After the first dephasing interval a walker that was launched from the antipode cannot be distinguished from a walker launched at the detector, so the arrival problem becomes a return problem. Second, the reflection $x\to-x$ combined with $\rmi\sigma_y$ also commutes with $U$ and leaves $P$ invariant. It maps $\ket{x_d,\up}$ onto $\ket{x_d,\dn}$, so both coin states at the detector give the same statistics. Together the two symmetries give $\Tr\,\cE^m(\Pi(\rho_0))=\tfrac12\Tr\,\cE^m(\Pi (P))$ for every $m$: the two initial states differ, but their survival statistics coincide.

The return problem has a convenient algebraic structure. Let $R_m=\Tr\,\cE^m( I_{2N})$. Since $W^2=W$ and $\Pi( I_{2N})= I_{2N}$, we have $\cE( I_{2N})= I_{2N}-\Pi (P)$, and applying $\cE^m$ to this identity gives
\begin{equation}
\Tr\,\cE^m(\Pi (P))=R_m-R_{m+1}.
\end{equation}
The left-hand side is twice the probability that the walker survives $m$ checks, $\Pr(n>m)=(R_m-R_{m+1})/2$. Summing over $m$, with $R_0=\Tr\, I_{2N}=2N$ and $R_m\to0$, we obtain
\begin{equation}
\begin{aligned}
\avg{n}&=\sum_{m\ge0}\Pr(n>m)=N,\\
\avg{n^2}&=\sum_{m\ge0}(2m+1)\Pr(n>m)=G-N,\\
G&\equiv\sum_{m\ge0}R_m .
\end{aligned}
\label{eq:kac}
\end{equation}
The first relation is a quantum analog of Kac's lemma~\cite{Kac1947}. The maximally mixed state is stationary under the free evolution, the detector carries the weight $1/N$ in it, and the mean number of checks needed for the return, starting at the detector with an unpolarized coin, is the inverse of this weight, i.e., the number of sites. Quantized mean return times of this kind are known for unitary walks~\cite{Grunbaum2013,Bourgain2014} and for iterated open dynamics~\cite{Sinkovicz2015,Sinkovicz2016}, and the mean number of checks under random probing, together with the relation $\avg{T}=\avg{n}\avg{t}$, was obtained in Ref.~\cite{Kessler2021}; return times under weak monitoring were studied in Refs.~\cite{Yin2025JCP,Heine2025}. With Eq.~\eqref{eq:randomsum}, it gives $\eta\avg{T}\to N$ for every coin angle. The second relation, which goes beyond the mean, says that the fluctuations are fixed by a single number $G=\Tr\,( I_{2N}-\cE)^{-1}( I_{2N})$, the mean number of checks summed over all $2N$ starting states. Inserting Eq.~\eqref{eq:kac} into Eq.~\eqref{eq:randomsum},
\begin{equation}
\CV^2_0\equiv\lim_{\eta\to0}\CV^2=\frac{G}{N^2}-1 .
\label{eq:CV0G}
\end{equation}

\subsection{The trace $G$}

We now compute $G$. The operator $Y=( I_{2N}-\cE)^{-1}( I_{2N})$ is block diagonal in the eigenspaces of $U$, and by its definition it satisfies $Y-\Pi(WYW)= I_{2N}$, i.e., $\Pi(PY+YP-PYP)= I_{2N}$. To write this equation block by block we number the eigenspaces by $l$ and denote by $V_l$ the matrix whose two columns are the components of the detector states $\ket{x_d,\up}$ and $\ket{x_d,\dn}$ in an orthonormal basis of the eigenspace $l$. With $A_l=V_lV_l^\dagger$ and the $2\times2$ matrix $\Lambda=\sum_{l}V_{l}^\dagger Y_{l}V_{l}$ the block $l$ of the equation reads
\begin{equation}
A_lY_l+Y_lA_l-V_l\Lambda V_l^\dagger= I_l .
\label{eq:block}
\end{equation}
The blocks are coupled only through $\Lambda$, which suggests the ansatz $\Lambda=\lambda\, I_2$. Equation~\eqref{eq:block} then becomes $A_lY_l+Y_lA_l= I_l+\lambda A_l$ and is solved by $Y_l=A_l^{-1}/2+\lambda\, I_l/2$. To close the argument, we insert this solution back into the definition of $\Lambda$. This requires the sum $\sum_lV_l^\dagger A_l^{-1}V_l$. For a two-dimensional eigenspace $V_l$ is an invertible $2\times2$ matrix and the term equals $ I_2$ (there are $N-2$ such eigenspaces). For each of the four one-dimensional eigenspaces the term is a projector on a coin eigenvector of $U(0)$ or of $U(\pi)$, and the two bands at each of these momenta add up to $ I_2$. Together with the completeness relation $\sum_lV_l^\dagger V_l= I_2$ we get $\Lambda=(N+\lambda)\, I_2/2$, hence $\lambda=N$, and the ansatz is consistent. Taking the trace of $Y$,
\begin{equation}
G=N^2+\frac12\sum_l\Tr\,A_l^{-1}.
\label{eq:G}
\end{equation}

\begin{figure*}[t]
\centering
\includegraphics[width=\textwidth]{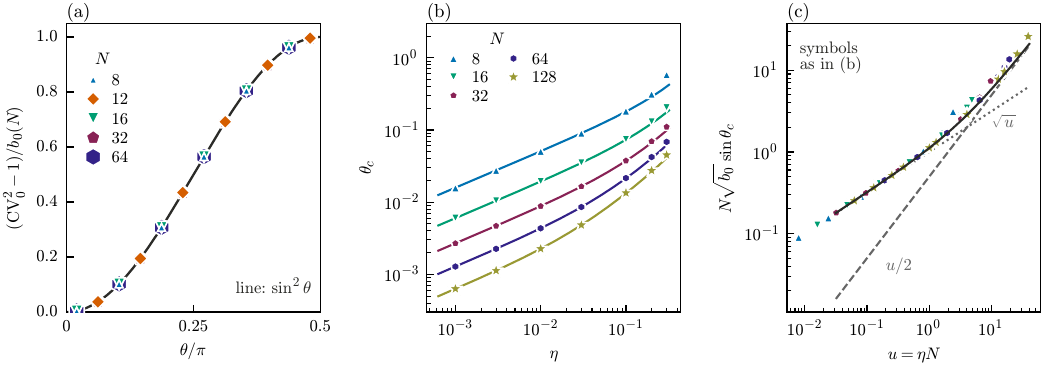}
\caption{The bottom edge and the lower left corner of the map. (a) Excess fluctuations in the weak-monitoring limit divided by $b_0(N)$. Symbols: exact solver at $\eta=10^{-6}$ for the ring sizes of Fig.~\ref{fig:maps}; line: $\sin^2\theta$, Eq.~\eqref{eq:CV0}. (b) Critical coin angle against detector efficiency. Symbols: exact boundary; lines: Eq.~\eqref{eq:thc}, no fitted parameter. Reset helps above each line. In (b) and (c) $N=8,16,32,64$ and $128$; each ring size has the same symbol and color in all panels and in Fig.~\ref{fig:line}. (c) Collapse of $N\sqrt{b_0(N)}\sin\theta_c$ against the number of checks per circuit $u=\eta N$ ($\eta\le0.3$). Solid line: Eq.~\eqref{eq:scaling}; dotted: $\sqrt u$; dashed: $u/2$. The collapse becomes exact for $N\to\infty$ at fixed $u$; at finite $N$ the corrections are of order $u/N$.}
\label{fig:smallangle}
\end{figure*}

A one-dimensional eigenspace has $A_l=1/N$. A two-dimensional eigenspace has $A_l=\Gamma_l/N$, where $\Gamma_l$ is a $2\times2$ matrix with unit diagonal and with the off-diagonal element $\alpha_k=\langle\chi_\pm(k)|\chi_\pm(-k)\rangle$ (defined up to a phase; only $|\alpha_k|$ enters). From the eigenvectors of $U(k)$ one finds
\begin{equation}
|\alpha_k|^2=\frac{\sin^2\theta\,\cos^2k}{1-\cos^2\theta\,\cos^2k},\qquad
\frac{|\alpha_k|^2}{1-|\alpha_k|^2}=\sin^2\theta\,\cot^2k ,
\label{eq:gamma}
\end{equation}
the same in both bands. Since $\Tr\,\Gamma_l^{-1}=2/(1-|\alpha_k|^2)=2+2\sin^2\theta\cot^2k$, Eq.~\eqref{eq:G} gives $G=2N^2+2N\sin^2\theta\sum_{j=1}^{N/2-1}\cot^2(2\pi j/N)$.
With the identity $\sum_{j=1}^{J-1}\cot^2(\pi j/J)=(J-1)(J-2)/3$~\cite{BerndtYeap2002} for $J=N/2$ and with Eq.~\eqref{eq:CV0G}, we arrive at the central result of this section,
\begin{equation}
\begin{aligned}
\CV^2&=1+\frac{2\sin^2\theta}{N}\sum_{j=1}^{N/2-1}\cot^2\frac{2\pi j}{N}=1+b_0(N)\,\sin^2\theta,\\
b_0(N)&\equiv\frac{(N-2)(N-4)}{6N}.
\end{aligned}
\label{eq:CV0}
\end{equation}
Since $1/\avg{T}\to\eta/N\to0$, the criterion function on the bottom edge of the map is
\begin{equation}
s(\theta,\eta\to0,N)=b_0(N)\,\sin^2\theta .
\label{eq:sbottom}
\end{equation}
Figure~\ref{fig:smallangle}(a) compares Eq.~\eqref{eq:CV0} with the exact solver at $\eta=10^{-6}$ for the five ring sizes of Fig.~\ref{fig:maps}.

Equation~\eqref{eq:sbottom} shows that for $N\ge6$ and $\eta\to0$ reset helps. Once the walker has dephased, the only trace of interference that survives is the coherence between the degenerate pairs $\ket{k,\pm}$ and $\ket{-k,\pm}$. When their coin states overlap, $|\alpha_k|>0$, the detector sees only one combination of the two, and the orthogonal combination is nearly dark, a weak-monitoring counterpart of the dark states of monitored quantum walks~\cite{Thiel2020,Wang2024}. The nearly dark combinations need many checks to be detected and produce a broad mixture of exponentials with very different rates, so that $\CV^2>1$. The reset helps restore the more absorbent combination after it has been depleted.

\section{Lower left corner: the small-angle phase boundary}\label{sec:boundary}

We now combine the two exact limits into a description of the lower left corner of the map. The idea is to expand the criterion function in the coin angle around the ballistic point. The zeroth-order term is the ballistic deficit $-s_0>0$ of Sec.~\ref{sec:ballistic}, and the second-order term is supplied by the weak-monitoring solution of Sec.~\ref{sec:weak}.

\subsection{Expansion around the ballistic point}

Acting with $\sigma_z$ on the coin maps $C(\theta)$ onto $C(-\theta)$, commutes with $S$ and $P$, and leaves $\rho_0$ invariant, so $s$ is an even function of $\theta$. Guided by Eq.~\eqref{eq:sbottom}, we write the expansion in powers of $\sin^2\theta$,
\begin{equation}
s(\theta,\eta,N)=s_0(\eta,N)+b(\eta,N)\,\sin^2\theta+O(\sin^4\theta),
\label{eq:sexp}
\end{equation}
with $s_0$ the ballistic value of Eq.~\eqref{eq:s0}. We call $b$ the curvature. For $\eta\to0$ it is known exactly, $b(0,N)=b_0(N)$ of Eq.~\eqref{eq:CV0}, and in this limit Eq.~\eqref{eq:sexp} has no higher terms at all. The key question is how strongly $b$ depends on $\eta$. We find numerically that for small efficiencies the dependence is weak: $b=b_0\,[1+O(\eta^2)]$, without a term linear in $\eta$.

\begin{figure*}[t]
\centering
\includegraphics[width=\textwidth]{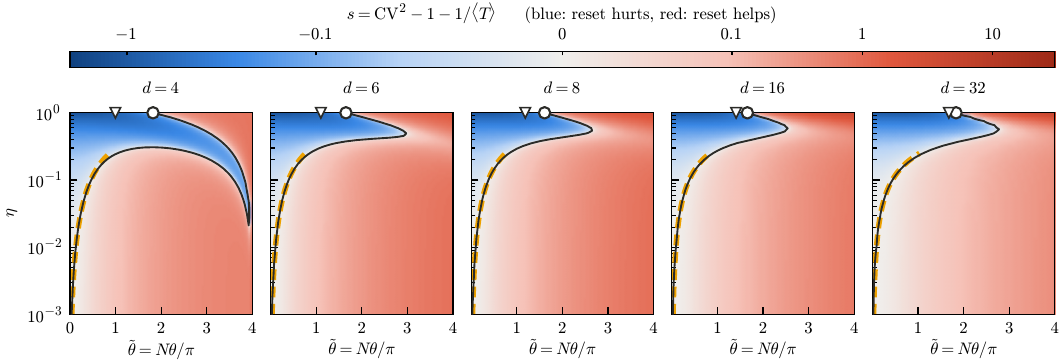}
\caption{The region in which reset hurts in the scaled coin angle $\tilde\theta=N\theta/\pi$, with a logarithmic axis for the efficiency, for $d=N/2=4,6,8,16$ and $32$; color scale as in Fig.~\ref{fig:maps}. Dashed line: small-angle boundary, Eq.~\eqref{eq:thc}, drawn up to $\eta=0.25$. Open circle on the top edge: boundary for the perfect detector from the exact line solver; triangle: its asymptotic form, Eq.~\eqref{eq:muc} (Sec.~\ref{sec:line}).}
\label{fig:zoom}
\end{figure*}

We denote by $\theta_c(\eta,N)$ the smallest coin angle at which $s$ changes sign. Replacing $b$ by $b_0$ in Eq.~\eqref{eq:sexp} and solving $s=0$ we obtain an approximation to it in closed form
\begin{equation}
\begin{aligned}
\sin^2\theta_c(\eta,N)&=\frac{-s_0(\eta,N)}{b_0(N)}=\\&=\frac{6N}{(N-2)(N-4)}\left[\frac{\eta^2}{(2-\eta)^2}+\frac{2\eta}{N(2-\eta)}\right].
\end{aligned}
\label{eq:thc}
\end{equation}
Reset helps for $\theta>\theta_c$ and hurts below. Figure~\ref{fig:zoom} shows the region in which reset hurts against the scaled angle $N\theta/\pi$, on a logarithmic efficiency axis, for every ring its left boundary follows Eq.~\eqref{eq:thc} at small $\eta$, and its shape depends only weakly on $N$.

\subsection{Two regimes and their scaling function}

The bracket in Eq.~\eqref{eq:thc} contains two terms, which come from the two parts of the ballistic deficit, Eq.~\eqref{eq:s0}. Their ratio is $\eta N/[2(2-\eta)]$. Note that
\begin{equation}
u=\eta N
\end{equation}
is the mean number of checks made during one circuit of the ring, and it separates two physically different regimes. To leading order in $1/N$,
\begin{equation}
\theta_c\simeq
\begin{cases}
\sqrt{6\eta}\,/N, & \eta N\ll1,\\[6pt]
\dfrac{\sqrt6\,\eta}{(2-\eta)\sqrt N}, & \eta N\gg1 .
\end{cases}
\label{eq:regimes}
\end{equation}
For $\eta N\ll1$ the walker makes many undetected runs between two checks, and it dephases. The deficit is then dominated by the discreteness term $1/\avg{T}\simeq\eta/N$, and the boundary is set by the dephased return statistics of Sec.~\ref{sec:weak}. This is the pinched lower end of the fin: its width vanishes as $\sqrt\eta$. For $\eta N\gg1$ the walker is checked several times per circuit. The deficit is dominated by the deterministic offset of the ballistic hitting time, the boundary is linear in $\eta$, and $\theta_c\propto N^{-1/2}$. Importantly, in both regimes $\theta_c\to0$ for $N\to\infty$.

The two regimes are limits of a single scaling function. At fixed $u$ the efficiency $\eta=u/N$ vanishes for $N\to\infty$, the factors $2-\eta$ tend to $2$, and Eq.~\eqref{eq:thc} becomes a function of $u$ alone,
\begin{equation}
N\sqrt{b_0(N)}\,\sin\theta_c\;\longrightarrow\;\frac12\sqrt{u\,(u+4)}\qquad(N\to\infty,\ u\ \mathrm{fixed}).
\label{eq:scaling}
\end{equation}
The two asymptotes of the square root, $\sqrt u$ for $u\ll1$ and $u/2$ for $u\gg1$, are the two regimes of Eq.~\eqref{eq:regimes}. Figure~\ref{fig:smallangle}(b) shows the exact boundary together with Eq.~\eqref{eq:thc}, and Fig.~\ref{fig:smallangle}(c) the collapse of all ring sizes onto the scaling function.

\section{Top edge: the perfect detector}\label{sec:line}

For $\eta=1$ every passage through the detector site is checked. Cutting the ring at $x_d$ we obtain the line of sites $|x|<d$ with perfect detectors at $x=\pm d$ and the walker in the middle. The detectors act as absorbing ends~\cite{Bach2004}. After each step the amplitude that arrived at $\pm d$ is removed. This is the model of~\cite{Chelminiak2025,Wojcik2026}; here we need the position of its phase boundary as a function of $d$.

\subsection{Front and wake}

At small coin angle the walker is most likely to cross the box without a single reflection. The amplitude of the ballistic front is $\cos^t\theta$ after $t$ steps. At $t=d$ it is absorbed. The survival probability at this time step is thus $1-\cos^{2d}\theta\simeq\theta^2d$. The remaining probability, of order $\theta^2d$, is left behind in a wake. The natural variable is
\begin{equation}
\mu=\theta d,
\end{equation}
in terms of which the weight of the wake is $\mu^2/d$. If the wake left the box as quickly as the front, the hitting time would be almost deterministic and reset would always hurt. The wake, however, can stay in the box for a very long time, and this rare but long-lived component is what ultimately makes the fluctuations large. We write
\begin{equation}
\avg{T}=d+\delta_1,\qquad\avg{T^2}=d^2+\delta_2,
\label{eq:deltas}
\end{equation}
where $\delta_1$ and $\delta_2$ are the contributions of the wake.

For $\mu\ll1$ the wake consists of walkers which were reflected exactly once. Importantly, in this limit of at most one reflection, there is no interference. The reflection at the site $j=0,\dots,d-1$ happens with probability $\sin^2\theta\simeq\theta^2$, and the reflected walker runs back and is absorbed by the left detector at the time $d+2j$. Hence $\delta_1=\theta^2\sum_j2j=\theta^2d(d-1)$ and $\delta_2=\theta^2\sum_j[(d+2j)^2-d^2]=\theta^2[2d^2(d-1)+\frac23d(d-1)(2d-1)]$, and from Eq.~\eqref{eq:s}
\begin{equation}
\begin{aligned}
s(\theta,1,N)&=-1-\frac1d+b(1,N)\,\theta^2+O(\theta^4),\\
b(1,N)&=\frac{(d-1)(4d+1)}{3d}=\frac{(N-2)(2N+1)}{3N}.
\end{aligned}
\label{eq:b1}
\end{equation}
The expansion Eq.~\eqref{eq:b1} would place the boundary at $\mu^2\simeq3d/4$, far outside the range $\mu\ll1$ in which it holds. At the boundary the walker is reflected many times, and we have to determine $\delta_1$ and $\delta_2$ for $\mu\gg1$. We do it in the limit $\theta\to0$, $d\to\infty$ at fixed $\mu$.

\begin{figure*}[t]
\centering
\includegraphics[width=\textwidth]{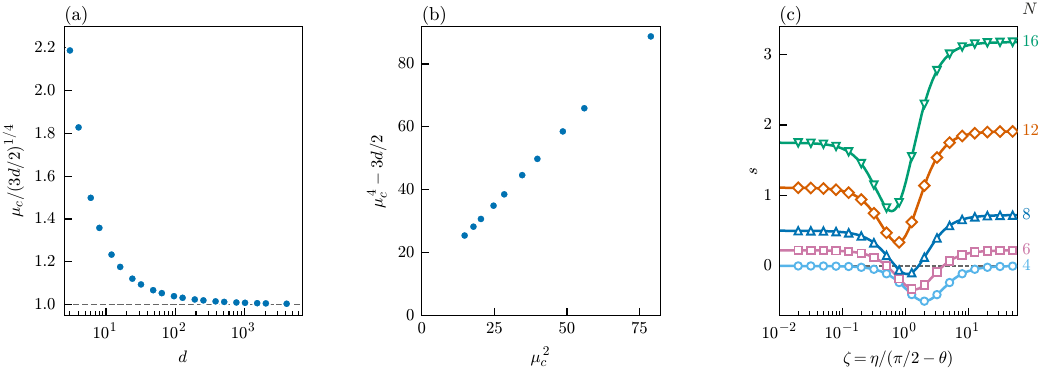}
\caption{Strong monitoring: the perfect detector and the reflecting edge. (a) Perfect detector: $\mu_c=\theta_cd$ from the exact line solver, divided by the asymptotic law $(3d/2)^{1/4}$ of Eq.~\eqref{eq:muc}, for $3\le d\le4096$; the dashed line marks the asymptote $1$. (b) The combination $\mu_c^4-3d/2$ against $\mu_c^2$ for $d\ge128$. The points lie on a straight line, consistent with the leading coefficient $3/2$ of Eq.~\eqref{eq:muc}. (c) Reflecting edge: criterion function against the number of checks per hopping time $\zeta=\eta/(\pi/2-\theta)$ for $N=4,6,8,12$ and $16$. Lines: Eq.~\eqref{eq:scorner}; symbols: exact walk at $\pi/2-\theta=10^{-3}$.}
\label{fig:line}
\end{figure*}

\subsection{A massive Dirac particle in an absorbing box}

Let $\psi_\up(x,t)$ and $\psi_\dn(x,t)$ be the two components of the wave function. One step of the walk, Eq.~\eqref{eq:U}, reads $\psi_\up(x+1,t+1)=\cos\theta\,\psi_\up(x,t)-\sin\theta\,\psi_\dn(x,t)$ and $\psi_\dn(x-1,t+1)=\sin\theta\,\psi_\up(x,t)+\cos\theta\,\psi_\dn(x,t)$. For small $\theta$ and for wave functions that vary slowly on the scale of the lattice this becomes, in the rescaled variables $\xi=x/d\in[-1,1]$ and $\bar t=t/d$,
\begin{equation}
\partial_{\bar t}\psi_\up=-\partial_\xi\psi_\up-\mu\,\psi_\dn,\qquad
\partial_{\bar t}\psi_\dn=\partial_\xi\psi_\dn+\mu\,\psi_\up ,
\label{eq:dirac}
\end{equation}
the Dirac equation in one dimension for a particle of mass $\mu$~\cite{Bialynicki1994,Strauch2006}. The same equation follows from the dispersion relation, Eq.~\eqref{eq:dispersion}, which near $k=0$ gives $\omega^2\simeq k^2+\theta^2$. Near $k=\pi$ the walk has a second, identical Dirac cone, shifted in quasi-energy by $\pi$. A perfect detector removes whatever reaches it and returns nothing. Therefore no amplitude enters the box from its ends: there are no right-movers at the left end and no left-movers at the right end,
\begin{equation}
\psi_\up(-1,\bar t)=0,\qquad\psi_\dn(+1,\bar t)=0 .
\label{eq:bc}
\end{equation}
Importantly even though no amplitude comes back from the detectors, part of the wave function is reflected from the detectors due to destructive interference see \cite{Bach2004,Chelminiak2025}.

We look for modes $\psi\propto\e^{-\rmi\Omega\bar t}$. Inside the box, Eq.~\eqref{eq:dirac} is solved by plane waves with wave number $\pm q$, where $\Omega^2=q^2+\mu^2$,
\begin{equation}
\psi_\up=A\,\e^{\rmi q\xi}+B\,\e^{-\rmi q\xi},\quad
\psi_\dn=\rmi\mu\left[\frac{A\,\e^{\rmi q\xi}}{\Omega+q}+\frac{B\,\e^{-\rmi q\xi}}{\Omega-q}\right].
\end{equation}
The first of the conditions in Eq.~\eqref{eq:bc} gives $B=-A\,\e^{-2\rmi q}$, and the second one then leads to the quantization condition
\begin{equation}
\e^{4\rmi q}=\frac{\Omega+q}{\Omega-q}.
\label{eq:quant}
\end{equation}
For real $q$ the right-hand side is real and larger than one, while the left-hand side has unit modulus. Hence $q$ must be complex: every mode leaks. The slowest modes are those with $|q|\ll\mu$. Expanding $\ln[(\Omega+q)/(\Omega-q)]=2q/\mu+O(q^3/\mu^3)$ in Eq.~\eqref{eq:quant}, we find
\begin{equation}
q_n=\frac{n\pi/2}{1+\rmi/(2\mu)}\simeq\frac{n\pi}{2}\left(1-\frac{\rmi}{2\mu}\right),\quad n=1,2,3,\dots .
\end{equation}
These are the standing waves of a box with hard walls, $\varphi_n(\xi)=\sin[n\pi(\xi+1)/2]$, normalized on the lattice as $\sum_x\varphi_n^2(x/d)=d$, with a small imaginary shift of the wave number. From $\Omega_n\simeq\mu+q_n^2/(2\mu)$ we get $\mathrm{Im}\,\Omega_n=-(n\pi/2)^2/(2\mu^2)$, so the probability carried by the mode $n$ decays as $\e^{-t/T_n}$ with the lifetime
\begin{equation}
T_n=\frac{d}{2|\mathrm{Im}\,\Omega_n|}=\frac{4\,d\,\mu^2}{\pi^2n^2}
\label{eq:Tn}
\end{equation}
steps. The lifetime grows as $\mu^2$, and there is a simple reason for it. Near the band edge the group velocity is $q/\mu$, so the particle needs a time of order $\mu$ to cross the box. Moreover, a slow massive particle is almost perfectly reflected by an absorbing end: the reflection probability is $1-O(q/\mu)$, so it takes of order $\mu$ attempts to leave. The absorbing detector acts on the slow part of the wake almost as a mirror.

It remains to find how much of the wake is caught in these modes. To leading order in $1/\mu$ the mode $n$ is $\varphi_n(\xi)$ times a constant spinor $(1,\pm\rmi)/\sqrt2$, with the sign given by the sign of the quasi-energy, and on the lattice $\sum_x\varphi_n^2(x/d)=d$. Its overlap with the initial state $\ket{0,\up}$ is therefore $\varphi_n^2(0)/(2d)=\sin^2(n\pi/2)/(2d)$. There are four families of modes with the same $q_n$ and $T_n$, two Dirac cones ($k\simeq0$ or $\pi$) times two signs of the quasi-energy; we call the modes with a given cone and a given sign a family. Hence the weight of the initial state in the modes with a given $n$ is
\begin{equation}
w_n=\frac2d\quad(n\ \mathrm{odd}),\qquad w_n=0\quad(n\ \mathrm{even}).
\label{eq:cn}
\end{equation}
Since $\varphi_n(0)=\sin(n\pi/2)$, the modes with even $n$ have a node at the starting
site, their overlap with $\rho_0$ vanishes, and they are not excited. The survival
probability is then a sum of diagonal terms $w_n\,\e^{-t/T_n}$ and of interference
terms between pairs of modes $a\neq b$, which oscillate as
$\e^{-\rmi(\Omega_a-\Omega_b^\ast)\bar t}$. A diagonal term contributes $w_nT_n$ to
$\avg{T}$, with $T_n=d/(2|\mathrm{Im}\,\Omega_n|)$, whereas an interference term of
comparable weight contributes at most of order $w_n\,d/|\Omega_a-\Omega_b|$. The
relative size of the interference terms is therefore set by the ratio of the width
$2|\mathrm{Im}\,\Omega_n|$ to the frequency separation.
Modes of different families differ in quasi-energy by at least $2\theta$, i.e., by at
least $2\mu$ in units of $\Omega$, so for them this ratio is of order $n^2/\mu^3$.
Within one family, consecutive excited modes ($n$ and $n+2$) are separated by
$\mathrm{Re}(\Omega_{n+2}-\Omega_n)\simeq(n+1)\pi^2/(2\mu)$, while their widths are
$2|\mathrm{Im}\,\Omega_n|=(n\pi/2)^2/\mu^2$, so the ratio is of order $n/\mu$.
The moments are dominated by the slow modes with $n\ll\mu$, since their contributions
fall off as $n^{-2}$ and $n^{-4}$. To leading order in $1/\mu$, the modes therefore
contribute incoherently,
\begin{equation}
\avg{T}-d\simeq\sum_{n\ \rm odd}w_nT_n,\quad
\avg{T^2}-d^2\simeq2\sum_{n\ \rm odd}w_nT_n^2 ,
\end{equation}
with corrections of relative order $1/\mu^2$.

\subsection{Moments and the boundary}

A mode with weight $w$ and lifetime $T$ contributes $w T$ to $\sum_tS_t$ and $2w T^2$ to $\sum_t(2t+1)S_t$. With Eqs.~\eqref{eq:Tn} and~\eqref{eq:cn}, and with the sums $\sum_{n\,\mathrm{odd}}n^{-2}=\pi^2/8$ and $\sum_{n\,\mathrm{odd}}n^{-4}=\pi^4/96$,
\begin{equation}
\delta_1=\sum_{n\,\mathrm{odd}}\frac2d\,\frac{4d\mu^2}{\pi^2n^2}=\mu^2,\quad
\delta_2=\sum_{n\,\mathrm{odd}}\frac4d\left(\frac{4d\mu^2}{\pi^2n^2}\right)^2=\frac23\,d\,\mu^4 .
\label{eq:d12}
\end{equation}
Inserting Eqs.~\eqref{eq:deltas} and~\eqref{eq:d12} into the criterion function, Eq.~\eqref{eq:s}, we find, for $1\ll\mu^2\ll d$,
\begin{equation}
s(\theta,1,N)\simeq-1+\frac{2\mu^4}{3d}=-1+\frac23\,\theta^4d^3 .
\label{eq:sline}
\end{equation}
This formula summarizes the physics of the top edge. Reset hurts as long as the hitting time is dominated by the deterministic front, $s\simeq-1$. The wake is rare, with probability $\mu^2/d$, but it lives for $d\mu^2$ steps, so it contributes $(\mu^2/d)(d\mu^2)^2=d\mu^4$ to the second moment, to be compared with $d^2$ from the front. The two are comparable for $\mu^4\sim d$. Setting Eq.~\eqref{eq:sline} to zero,
\begin{equation}
\mu_c^4=\frac32\,d\Longrightarrow\theta_c(1,N)\simeq\left(\frac32\right)^{1/4}d^{-3/4}=\left(\frac{12}{N^3}\right)^{1/4}.
\label{eq:muc}
\end{equation}
Note that for $\mu\gg1$ the criterion function at the top edge grows as $\theta^4$, in contrast to the $\sin^2\theta$ growth in Eq.~\eqref{eq:sexp} at weak monitoring. The mechanism that broadens the distribution is different: not the nearly dark combinations of degenerate eigenmodes, but slow standing waves trapped between two almost reflecting detectors. To test Eq.~\eqref{eq:muc}, we located the phase boundary of the line with the exact solver for $3\le d\le4096$ (Fig.~\ref{fig:line}(a,b)).

Comparing Eq.~\eqref{eq:muc} with Eq.~\eqref{eq:regimes}, we see that the two ends of the fin scale differently: asymptotically, at a fixed small efficiency the width of the fin decreases as $N^{-1/2}$, while at the top edge it decreases as $N^{-3/4}$. At the accessible sizes neither exponent is reached, but in every ring we computed the fin is wider below the top edge than on it.

\section{Right edge: the reflecting coin}\label{sec:corner}

We now turn to the opposite side of the map, $\theta\to\pi/2$, where the maps for small rings show the two disconnected islands. Let
\begin{equation}
\varepsilon=\frac\pi2-\theta\ll1 .
\end{equation}

\subsection{Dimers and slow hopping}

It is instructive to start exactly at $\theta=\pi/2$. Here the coin maps $\ket{\up}\to\ket{\dn}$ and $\ket{\dn}\to-\ket{\up}$, and, following a basis state for two steps, we get
\begin{equation}
\ket{j,\dn}\;\stackrel{U}{\longrightarrow}\;-\ket{j+1,\up}\;\stackrel{U}{\longrightarrow}\;-\ket{j,\dn}.
\end{equation}
The walker bounces between the sites $j$ and $j+1$ and never leaves them. The Hilbert space therefore splits into $N$ invariant two-dimensional subspaces spanned by $\ket{j,\dn}$ and $\ket{j+1,\up}$, which we call dimers and label by $j=0,\dots,N-1$. Since $U^2=- I_{2N}$, the quasi-energies are $\pm\pi/2$ for every dimer: the spectrum consists of two flat bands, with the eigenstates $\ket{j,\pm}=(\ket{j,\dn}\pm\rmi\ket{j+1,\up})/\sqrt2$. A walker which starts at $\theta=\pi/2$ is never detected.

Slightly away from this point, the coin does not reverse the walker completely, and a small amplitude leaks to the neighboring dimers at every step. From the dispersion relation, Eq.~\eqref{eq:dispersion}, with $\cos\theta=\sin\varepsilon$,
\begin{equation}
\omega_\pm(k)=\pm\left(\frac\pi2-\varepsilon\cos k\right)+O(\varepsilon^3).
\end{equation}
Each flat band acquires a width $2\varepsilon$, and its dispersion $\mp\varepsilon\cos k$ is that of a tight-binding ring with nearest-neighbor hopping amplitude $\varepsilon/2$. The dimers become mobile, but they hop on the time scale of $1/\varepsilon$ steps. It is then natural to measure time in units of the hopping time,
\begin{equation}
\tau=\varepsilon\,t ,
\end{equation}
in which the hopping amplitude is $1/2$. The two bands are separated by $\pi$ in quasi-energy, so every interference term between them changes sign from one step to the next and averages out on the slow time scale. To leading order in $\varepsilon$ each band evolves independently. The band of the states $\ket{j,-}$, which have the eigenvalue $-\rmi$ of $U$ and the quasi-energy close to $+\pi/2$, evolves under the Hamiltonian
\begin{equation}
H=-\frac12\sum_{j=0}^{N-1}\big(\ket{j}\bra{j+1}+\ket{j+1}\bra{j}\big),
\label{eq:Hring}
\end{equation}
where $\ket{j}$ now labels a dimer. The band of the states $\ket{j,+}$ evolves under $-H$. The staggered transformation $\ket{j}\to(-1)^j\ket{j}$ maps $-H$ onto $H$, so after this change of gauge in one band the two bands evolve identically.

\subsection{The detector as a random projective probe}

The detector site $x_d=d$ belongs to two dimers. $\ket{x_d,\up}$ is a component of the dimer $L=d-1$ and $\ket{x_d,\dn}$ of the dimer $D=d$. Writing these two states in the band basis, $\ket{x_d,\up}=(\ket{L,+}-\ket{L,-})/(\rmi\sqrt2)$ and $\ket{x_d,\dn}=(\ket{D,+}+\ket{D,-})/\sqrt2$, the projector of the detector splits into a part that acts within each band and a part that connects the two bands,
\begin{equation}
P=\frac12\,Q\otimes I_{\pm}+B,\qquad Q=\ket{L}\bra{L}+\ket{D}\bra{D},
\label{eq:PQB}
\end{equation}
where $I_\pm$ is the identity on the band index, $\Qb= I_{N}-Q$, and $B=\frac12(\ket{D,+}\bra{D,-}-\ket{L,+}\bra{L,-})+\mathrm{h.c.}$ The factor $1/2$ in front of $Q$ is the fraction of time that a dimer spends on the detector site. In the interaction picture with respect to the fast phases $\e^{\mp\rmi\pi t/2}$ of the two bands $B$ changes sign between even and odd steps. Suppose now that the checks are rare on the scale of a single step, $\eta\ll1$. Then, as before, the parity of the step is random. Averaging the null outcome $W\rho W$ over the two parities gives
\begin{eqnarray}\nonumber
&\frac12\sum_{\pm}\Big( I_{N}-\frac Q2\mp B\Big)\rho\Big( I_{N}-\frac Q2\mp B\Big)=\\&=\Big( I_{N}-\frac Q2\Big)\rho\Big( I_{N}-\frac Q2\Big)+B\rho B .
\end{eqnarray}
Let $r$ be the sum of the two diagonal band blocks of the density matrix, taken in the staggered gauge, $r = \rho_{--} + g \rho_{++} g$. Here $\rho_{++}$ and $\rho_{--}$ are the diagonal blocks of $\rho$ in the bands $+$ and $-$, and $g\ket j=(-1)^j\ket j$ is the staggered gauge transformation. It is a density matrix of a single particle hopping between the $N$ dimers, and a check with a null outcome maps it as
\begin{equation}
r\;\longmapsto\;\Big( I_{N}-\frac Q2\Big)r\Big( I_{N}-\frac Q2\Big)+\frac14\,QrQ=\frac12\,r+\frac12\,\Qb\,r\,\Qb .
\label{eq:halfcheck}
\end{equation}
With probability one half a check is a complete projective measurement of the pair of dimers $\{L,D\}$ that touch the detector, and with probability one half it does nothing.

Checks happen with probability $\eta$ per step and half of them are effective, so in the slow time $\tau$ the effective checks form a Poisson process with the rate $\gamma=\eta/(2\varepsilon)$. Between them the particle evolves under $H$. The unnormalized state therefore obeys
\begin{equation}
\frac{\rmd r}{\rmd\tau}=-\rmi\,[H,r]+\gamma\,\big(\Qb\,r\,\Qb-r\big)\equiv\cL\,r,
\label{eq:lindblad}
\end{equation}
where $\gamma=\frac\zeta2$ and $\zeta\equiv\frac{\eta}{\varepsilon}=\frac{\eta}{\pi/2-\theta}$. Its trace is the probability that the walker has not been detected yet. The initial state $\ket{0,\up}$ lies in the dimer $N-1$ and is shared equally between the two bands, so $r(0)=\ket{N-1}\bra{N-1}$. Equation~\eqref{eq:lindblad} is the problem of the first detection under random projective probing, studied in~\cite{Kessler2021}, for a tight-binding particle on a ring.

\begin{figure*}[t]
\centering
\includegraphics[width=\textwidth]{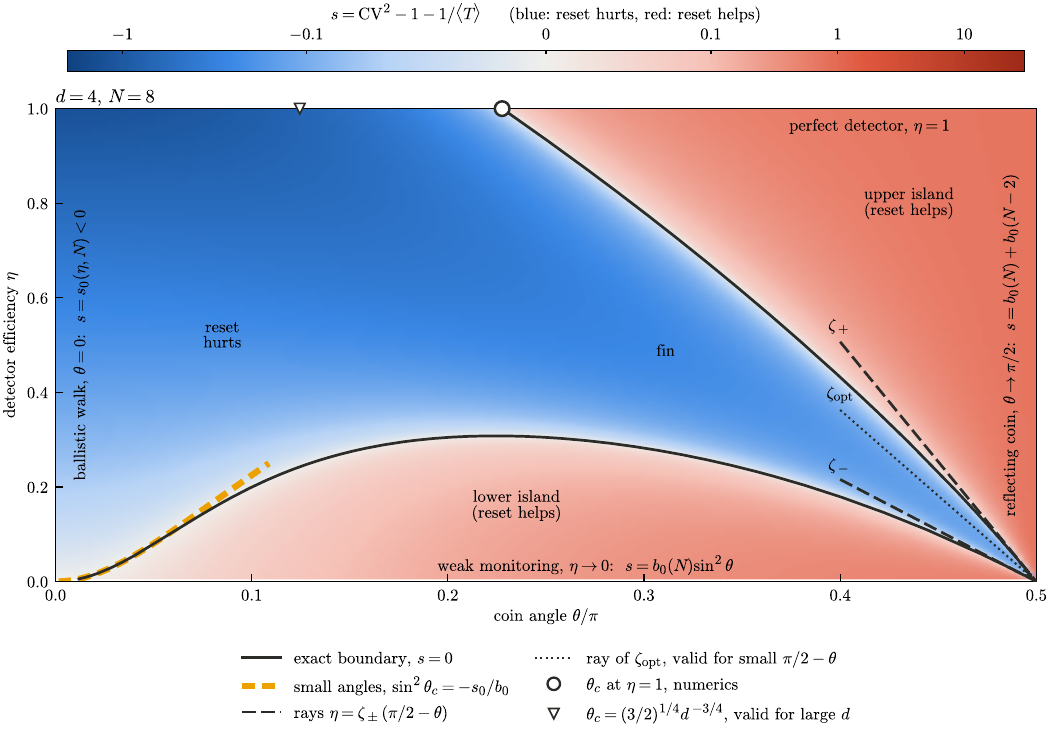}
\caption{Analytic results on the phase map for $d=4$ ($N=8$). Colors: criterion function $s$, Eq.~\eqref{eq:s}, reset helps where $s>0$ (red) and hurts where $s<0$ (blue). Solid black line: phase boundary $s=0$ from the exact solver. Gold line: small-angle boundary with the weak-monitoring curvature $b_0(N)$, Eq.~\eqref{eq:thc}, drawn for $\eta\le0.25$. Dashed black lines: the rays $\eta=\zeta_\pm(\pi/2-\theta)$, where $\zeta_-=0.687$ and $\zeta_+=1.614$ are the two zeros of the criterion function, Eq.~\eqref{eq:scorner}; the rays are exact for $\pi/2-\theta\to0$, and for $\pi/2-\theta\gtrsim0.03$ the true boundary bends away from them. Dotted black line: the ray of the rate $\zopt$, Eq.~\eqref{eq:zopt}, at which the mean hitting time is minimal. Symbols on the top edge: critical angle for the perfect detector obtained numerically (circle) and from the asymptotic law, Eq.~\eqref{eq:muc} (triangle), which holds for large $d$ and is shown here only for orientation. The labels along the edges give the limiting values of $s$: $s_0(\eta,N)$ of Eq.~\eqref{eq:s0} for $\theta=0$, $b_0(N)\sin^2\theta$ of Eq.~\eqref{eq:sbottom} for $\eta\to0$, and $b_0(N)+b_0(N-2)$, i.e., $\kappa_Z-2$ of Eq.~\eqref{eq:kappas}, for $\theta\to\pi/2$ at fixed $\eta>0$ (i.e., $\zeta\to\infty$). The upper and lower islands are the two regions in which reset helps; the fin is the part of the region in which it hurts which separates them and reaches the corner $\theta=\pi/2$, $\eta=0$.}
\label{fig:summary}
\end{figure*}

The effective model contains, besides $N$, a single parameter, the number $\zeta$ of checks per hopping time. Lines of constant $\zeta$ are straight rays that leave the corner $(\theta,\eta)=(\pi/2,0)$ of the map. Figure~\ref{fig:summary} shows that the two zeros $\zeta_\pm$ of the criterion function, derived below, are the rays along which the phase boundary leaves this corner; for $N=8$ they bound the region in which reset hurts that separates the two regions in which it helps.

\subsection{Folding the ring}

The reflection $j\to N-1-j$ exchanges the two dimers of the detector, $L\leftrightarrow D$, as well as the dimers $N-1\leftrightarrow0$, and it commutes with $H$ and with $Q$. The dynamics therefore splits into a symmetric and an antisymmetric sector, and the initial state has weight one half in each of them. Each sector is a chain of $d=N/2$ sites. Its site $1$ is the folded pair of the detector, its site $d$ is the folded pair that contains the start. The two sectors are mapped onto each other by the staggered transformation together with $H\to-H$, which does not change the detection statistics. It is therefore enough to study one chain of $d$ sites, with the Hamiltonian
\begin{equation}
H_{jk}=-\frac12\big(\delta_{j,k+1}+\delta_{j+1,k}\big)-\frac12\,\delta_{jk}\,(\delta_{j1}+\delta_{jd}),
\label{eq:chain}
\end{equation}
with $j,k=1,\dots,d$. Detection occurs on site $1$, i.e., $Q=\ket1\bra1$, and the walker starts on site $d$. The chain is symmetric under the exchange of its ends. Every eigenmode $\varphi_a$ of $H$ therefore has the same weight at the start and at the detector,
\begin{equation}
\nu_a\equiv|\varphi_a(1)|^2=|\varphi_a(d)|^2 .
\label{eq:ua}
\end{equation}
As in Sec.~\ref{sec:weak}, this property turns the arrival problem into a return problem.

\subsection{Mean hitting time: search against freezing}

Before solving Eq.~\eqref{eq:lindblad}, it is worth anticipating the answer from its two limits, which correspond to two different reasons for which detection can be slow. The same competition between search and freezing was found for random probing of a tight-binding ring in Ref.~\cite{Kessler2021}; here we obtain both costs in closed form for the chain of dimers.

\emph{Rare probing, $\gamma\to0$.} Between two checks the particle evolves for a long time, and all coherences between the eigenmodes of the chain dephase. A check finds the particle that occupies the mode $a$ with probability $\nu_a$. If it fails, the projection $\Qb$ redistributes the remaining weight among the modes, and the process repeats. This is a classical Markov chain on the $d$ modes, and the same argument as in Eq.~\eqref{eq:kac} shows that the mean number of effective checks is equal to the number of modes, $d$, provided that the initial weights coincide with the detection weights. By Eq.~\eqref{eq:ua}, they do. The mean time is thus $d/\gamma$, and it decreases when the probing becomes more frequent. We call it the search cost.

\emph{Frequent probing, $\gamma\to\infty$.} Now every failed check projects the particle out of the detector site before significant amplitude can build up there. This is analogous to the quantum Zeno effect~\cite{Misra1977,Facchi2002}. To leading order the particle is confined to the remaining $d-1$ sites, where it evolves under the restricted Hamiltonian $\Qb H\Qb$. Detection still happens, through the coherence between the detector site and its neighbor, which is created by the hopping and destroyed by the checks at the rate $\gamma$. Eliminating this coherence, one finds that an eigenmode $\phi_a$ of the frozen chain leaks into the detector at the rate $|\phi_a(2)|^2/(2\gamma)$. The mean time therefore grows linearly with $\gamma$. We call it the freezing cost.

The exact solution shows that these two contributions are the complete answer.
Integrating the master equation over all times and using $r(\infty)=0$ gives a linear
equation for the time-integrated density matrix $X=\int_0^\infty r(\tau)\,\rmd\tau$,
\begin{equation}
\rmi[H,X]+\gamma\,\mathcal D(X)=r(0) ,
\label{eq:Xeq}
\end{equation}
where $\mathcal D(X)=X-\Qb X\Qb$. Its solution has the closed form
\begin{equation}
X_{jk}=\frac{\delta_{jk}}{\gamma}+\rmi\,\sgn(k-j)+2\gamma\,\big[\min(j,k)-1\big],
\label{eq:X}
\end{equation}
i.e., $X=I_{d}/\gamma+\rmi\,\mathcal S+2\gamma\,\cM$ with $\mathcal S_{jk}=\sgn(k-j)$ and $\cM_{jk}=\min(j,k)-1$, $j,k=1,\dots,d$.
Inserting Eq.~\eqref{eq:X} into Eq.~\eqref{eq:Xeq} shows by direct calculation that it is a
solution. Since no state of the chain escapes detection, the left-hand
side of Eq.~\eqref{eq:Xeq} is an invertible linear map of $X$, so the solution is unique and
Eq.~\eqref{eq:X} is the time-integrated density matrix.
The three terms have a direct interpretation. The first one is a uniform occupation of all sites, the rare-probing picture. The second, imaginary and antisymmetric one is the probability current which flows from the start toward the detector. The third one is the occupation of the Zeno-frozen chain; the matrix $\min(j,k)-1$ is the Green function of a chain with an absorbing end at the detector. The trace of Eq.~\eqref{eq:X} is the mean detection time, $\avg{\tau}=d/\gamma+d(d-1)\gamma$, or, in the original variables,
\begin{equation}
\varepsilon\avg{T}=\frac N\zeta+\frac{N(N-2)}{8}\,\zeta\equiv T_K+T_Z .
\label{eq:Tcorner}
\end{equation}
The search cost $T_K$ falls with $\zeta$ and the freezing cost $T_Z$ grows with it. Their sum is minimal where the two are equal,
\begin{equation}
\zopt=\sqrt{\frac{8}{N-2}},\qquad\varepsilon\avg{T}_{\min}=N\sqrt{\frac{N-2}{2}} .
\label{eq:zopt}
\end{equation}
Thus, close to the reflecting edge, the reset-free MHT is minimized by a detector that is far from perfect, with the efficiency $\eta_{\mathrm{opt}}\simeq\zopt\,(\pi/2-\theta)$. For the fluctuations, the most convenient variable is the share of the mean time which is due to searching,
\begin{equation}
w\equiv\frac{T_K}{T_K+T_Z}=\frac{1}{1+(\zeta/\zopt)^2} .
\label{eq:w}
\end{equation}
It runs from $w=1$ for rare probing to $w=0$ in the Zeno limit, and it is equal to $1/2$ at the optimal rate.

\subsection{Fluctuations}

We now aim to obtain the second moment of the reset-free hitting time. It is useful first to understand why it has to be a polynomial in $\gamma$ and $1/\gamma$, as the mean is. The moments of the detection time are traces of powers of the inverse generator, $\avg{\tau^m}=m!\,\Tr\,[(-\cL)^{-m}r(0)]$. The inverse is the adjugate matrix, a polynomial in $\gamma$, divided by the determinant, and the determinant is 
\begin{equation}
\det(-\cL)=\mathrm{const}\times\gamma^{d}.
\label{eq:det}
\end{equation}
A heuristic argument for this is that the determinant, which is a polynomial in $\gamma$, behaves as $\gamma^d$ at both ends of the $\gamma$ axis. For $\gamma\to\infty$ the $2d-1$ matrix elements of $r$ that touch the detector site decay at the rate $\gamma$, the $(d-1)(d-2)$ coherences of the frozen chain oscillate at the finite frequencies of $\Qb H\Qb$, and the $d-1$ frozen populations decay at the Zeno rates, which are proportional to $1/\gamma$, so the product of all eigenvalues scales as $\gamma^{2d-1}\gamma^{-(d-1)}=\gamma^d$. For $\gamma\to0$ the $d(d-1)$ coherences oscillate at the finite frequencies of $H$ and the $d$ populations decay at rates proportional to $\gamma$, the product is again $\gamma^d$. A polynomial that grows as $\gamma^d$ at infinity and vanishes as $\gamma^d$ at the origin is a monomial. For the chain, Eq.~\eqref{eq:det} is confirmed by the exact solution, Eq.~\eqref{eq:X}, and by Appendix~\ref{app:second}. The argument holds for any real Hamiltonian probed by a rank-one projector at Poisson times, provided that the spectra of $H$ and $\Qb H\Qb$ are nondegenerate and that every eigenmode is coupled to the detector.

Two consequences follow. First, every moment is a finite sum of powers of $\gamma$, and since $\avg{\tau^m}$ can grow at most as $\gamma^{-m}$ for rare probing and as $\gamma^m$ in the Zeno limit, the powers range from $-m$ to $m$. Second, because $H$ is real, the transposition of $r$ reverses the sign of the Hamiltonian term of $\cL$ and leaves the rest unchanged; hence $\avg{\tau^m}(-\gamma)=(-1)^m\avg{\tau^m}(\gamma)$ and only every second power is present. Together,
\begin{equation}
\avg{\tau}=\frac{\tau_K}{\gamma}+\tau_Z\gamma,\qquad\avg{\tau^2}=\frac{c_{-2}}{\gamma^2}+c_0+c_2\,\gamma^2 ,
\label{eq:laurent}
\end{equation}
with constants $\tau_K$, $\tau_Z$, $c_{-2}$, $c_0$ and $c_2$ that depend only on the size of the system. The absence of a constant term in the mean, which could look accidental in Eq.~\eqref{eq:Tcorner}, is thus a consequence of time-reversal symmetry. For the chain $\tau_K=d$ and $\tau_Z=d(d-1)$. The second moment is fixed by three numbers. Two of them, $c_{-2}$ and $c_2$, belong to the two limits, and only the middle coefficient $c_0$ requires information from intermediate $\gamma$. All three are computed in Appendix~\ref{app:second}:
\begin{equation}
\begin{aligned}
c_{-2}&=\frac{d(d+1)(d+2)}{3},\qquad c_0=\frac{4d(d-1)(2d-1)}{3},\\
c_2&=\frac{d(d-1)(2d-1)(d^2-d+2)}{3}.
\end{aligned}
\label{eq:ace}
\end{equation}

In terms of the two costs in Eq.~\eqref{eq:Tcorner}, the second moment takes the form
\begin{equation}
\varepsilon^2\avg{T^2}=\kappa_K\,T_K^2+\beta\,T_KT_Z+\kappa_Z\,T_Z^2 ,
\label{eq:T2corner}
\end{equation}
with
\begin{equation}
\kappa_K=2+b_0(N),\qquad\kappa_Z=2+b_0(N)+b_0(N-2),
\label{eq:kappas}
\end{equation}
where $\beta=\frac{8(N-1)}{3N}$ and $b_0$ is the function defined in Eq.~\eqref{eq:CV0}. If the detection time were a single exponential stage with mean $T_K$, its second moment would be $2T_K^2$. The coefficients $\kappa_K$ and $\kappa_Z$ exceed $2$ because in both limits the detection time is a mixture of modes that are detected at very different rates. For rare probing the excess is $b_0(N)$, in agreement with the weak-monitoring result, Eq.~\eqref{eq:sbottom}, at $\theta=\pi/2$. It comes from the modes with small weight $\nu_a$ at the detector. In the Zeno limit the particle is frozen in the chain of $d-1$ sites, each mode of this chain leaks at its own rate, and the long-wavelength modes, which have very little weight next to the detector, leak very slowly. The Zeno excess is larger than the rare-probing one by $b_0(N-2)$, which coincides with the value of $b_0$ for a ring shorter by two sites (the frozen chain has $d-1$ sites). The cross coefficient $\beta$ tells how the two costs combine. For two independent stages in series it would be equal to $2$, and for a single stage whose mean happened to be $T_K+T_Z$ it would be equal to $4$. The actual value lies between $2$ (for $N=4$) and $8/3$ (for $N\to\infty$): the search and the freezing add up much more like two independent stages than like a single one.

Dividing Eq.~\eqref{eq:T2corner} by $(T_K+T_Z)^2$, and noting that the term $1/\avg{T}$ of the criterion is of order $\varepsilon$, we obtain the limit of the criterion function at the reflecting edge,
$s(\zeta,N)=\lim_{\varepsilon\to0}s(\pi/2-\varepsilon,\zeta\varepsilon,N)$, in closed form,
\begin{equation}
s(\zeta,N)=\kappa_K\,w^2+\beta\,w(1-w)+\kappa_Z\,(1-w)^2-2 ,
\label{eq:scorner}
\end{equation}
with $w$ given by Eq.~\eqref{eq:w}. Figure~\ref{fig:line}(c) compares Eq.~\eqref{eq:scorner} with the exact walk at $\varepsilon=10^{-3}$.

For $N=6$ and $8$, setting Eq.~\eqref{eq:scorner} to zero gives two solutions $\zeta_\pm$, which lead to a noticeable separation of the ``reset helps'' islands (see Fig.~\ref{fig:summary}). For $N=4$ the function of Eq.~\eqref{eq:scorner} is never positive, and for $N\ge10$ it is positive for every $\zeta$. The rays $\eta=\zeta_\pm\varepsilon$ are exact for $\varepsilon\to0$; for $\varepsilon\gtrsim0.03$ the true boundary bends away from them. Numerically, the limit $s\to b_0(N)+b_0(N-2)$ for $\theta\to\pi/2$ holds at every fixed $\eta$, including $\eta=1$, although the derivation above assumes $\eta\ll1$.

\section{Summary and outlook}\label{sec:discussion}

In this work we have studied when stochastic resetting shortens the mean hitting time of a quantum walk on a ring that is monitored by a single imperfect detector. As for classical stochastic processes, whether a weak reset helps is decided by the first two moments of the reset-free hitting time. We have computed the resulting phase map exactly and explained its features.

For the ballistic walk the hitting time is a shifted geometric variable and a reset with a constant probability always hurts. A reset at a fixed time would help here: resetting the walker right after a missed passage, at step $d+1$, gives $\avg{T}=(d+1-\eta)/\eta$ instead of $N/\eta-N/2$; the criterion $s$ concerns constant-$p$ reset only. For rare checks the walker dephases between them, the detection problem becomes a Markov chain over the eigenspaces of the walk, and we obtained from it an approximate closed-form phase boundary with two regimes set by the number of checks per circuit. For the perfect detector the problem maps onto a line with two absorbing ends, and its broad hitting-time distribution comes from slow standing waves of a massive Dirac particle that leak to the detectors. Near the reflecting coin the walk reduces to a slow tight-binding walk of dimers probed at Poisson times; the moments of the detection time are short polynomials in the probing rate, and the mean is the sum of a search cost and a Zeno cost, which separates the two regions in which reset helps in small rings.

The central finding of this work is that, apart from the smallest rings, resetting shortens the mean hitting time in most of the parameter plane, and it fails only in a thin region next to the ballistic walk that shrinks as the ring grows. In each limit the advantage comes from a hitting-time distribution broader than an exponential, produced by nearly dark combinations of degenerate modes, by slow standing waves, or by Zeno freezing, and reset helps by cutting off its slow part.

Our results are limited in several ways. The criterion is local in the reset probability and refers to the protocol in which a reset replaces a step. We considered a single detector opposite the initial position on a ring with an even number of sites, and the closed-form boundaries are asymptotic: at the sizes we computed, their scaling with the size of the ring is not yet reached. Looking forward, it remains to be seen how the advantage behaves at a finite reset probability, with several detectors, and on other graphs and coins. The method used here, reducing each edge of the map to a solvable limit, should carry over to these cases. Monitored quantum walks~\cite{Wang2024,Yin2025PNAS} and stochastic resets with mid-circuit measurements~\cite{Murauer2026} have already been implemented on quantum processors, so the map could be tested directly.

\begin{acknowledgments}
We are supported by University of Gdańsk within the UGrants-start (Grant No.~533-BG60-GS1M-26). We acknowledge the use of Claude; we checked all the results.
\end{acknowledgments}

\section*{Data Availability Statement}
The data that support the findings of this article are openly available at 
\cite{code}.

\appendix 
\section{The second moment of the detection time of the chain}\label{app:second}

To obtain the second moment we use the adjoint object, the mean-time operator $\ell=(-\cL^\dagger)^{-1}( I_{d})$. It satisfies
\begin{equation}
\rmi\,[H,\ell]-\gamma\,\mathcal D(\ell)=- I_{d} ,
\label{eq:elleq}
\end{equation}
and $\Tr(\ell\rho)$ is the mean detection time for an arbitrary initial state $\rho$. Since $\avg{\tau^2}=2\,\Tr[(-\cL)^{-2}r(0)]=2\,\Tr[ I_{d}\,(-\cL)^{-1}X]$, the second moment is
\begin{equation}
\avg{\tau^2}=2\,\Tr(\ell X).
\label{eq:tau2}
\end{equation}
Based on the previous result, we guess a solution of the form $\ell=\ell_{-1}/\gamma+\ell_0+\ell_1\gamma$, under which Eq.~\eqref{eq:elleq} splits into
\begin{equation}
\begin{aligned}
&[H,\ell_{-1}]=0,&\qquad&\rmi\,[H,\ell_0]-\mathcal D(\ell_{-1})=- I_{N},\\
&\rmi\,[H,\ell_1]-\mathcal D(\ell_0)=0,&\qquad&\mathcal D(\ell_1)=0 .
\end{aligned}
\label{eq:hierarchy}
\end{equation}
The three matrices have closed forms in the position basis. With $j_<=\min(j,k)$ and $j_>=\max(j,k)$,
\begin{equation}
(\ell_{-1})_{jk}=\frac d2\,\delta_{jk}+\frac14+(-1)^{j+k}\,\frac{(2j_<-1)(2d-2j_>+1)}{4},\label{eq:lm1}
\end{equation}
\begin{equation}
(\ell_0)_{jk}=-\rmi\,\sgn(k-j)
\begin{cases}\dfrac{j_>-j_<}{2}, & j_>-j_<\ \mathrm{even},\\[8pt] d-\dfrac{j_<+j_>-1}{2}, & j_>-j_<\ \mathrm{odd},\end{cases}\label{eq:l0}
\end{equation}
\begin{equation}
(\ell_1)_{jk}=
\begin{cases}(j_<-1)(2d-j_>), & j_>-j_<\ \mathrm{even},\\[4pt](j_<-1)(j_>-1), & j_>-j_<\ \mathrm{odd}.\end{cases}\label{eq:l1}
\end{equation}
These solutions satisfy the four relations in Eq.~\eqref{eq:hierarchy}. The matrices have a simple spectral meaning. $\ell_{-1}$ commutes with $H$; in the eigenmodes of the chain, it is diagonal with the entries $1/(2\nu_a)+d/2$, the mean number of effective checks that are needed when the particle starts in the mode $a$. $\ell_1$ lives on the frozen chain and is diagonal in its eigenmodes $\phi_a$ with the entries $2/|\phi_a(2)|^2$, the inverse Zeno-like leak rates. The diagonal of $\ell$ gives the mean detection time for a start at an arbitrary site $j$ of the chain,
\begin{equation}
\avg{\tau}_j=\frac1\gamma\left[\frac d2+\frac14+\frac{(2j-1)(2d-2j+1)}{4}\right]+(j-1)(2d-j)\,\gamma ,
\end{equation}
which for $j=d$ reduces to $d/\gamma+d(d-1)\gamma$.

Inserting $X= I_{d}/\gamma+\rmi\,\mathcal S+2\gamma\,\cM$ into Eq.~\eqref{eq:tau2} and collecting the powers of $\gamma$, we obtain the three coefficients of Eq.~\eqref{eq:laurent},
\begin{equation}
\begin{aligned}
c_{-2}&=2\,\Tr\,\ell_{-1},\qquad c_2=4\,\Tr(\ell_1\cM),\\
c_0&=2\,\big[\Tr\,\ell_1+\rmi\,\Tr(\ell_0\mathcal S)+2\,\Tr(\ell_{-1}\cM)\big],
\end{aligned}
\end{equation}
while the odd powers vanish, because $\ell_{\pm1}$, $\cM$ and $ I_{d}$ are symmetric and $\ell_0$ and $\mathcal S$ are antisymmetric. All traces are sums of polynomials. We find $\Tr\,\ell_{-1}=d(d+1)(d+2)/6$, $\Tr\,\ell_1=d(d-1)(2d-1)/3$, $\rmi\,\Tr(\ell_0\mathcal S)=-d(d^2-1)/3$, $2\,\Tr(\ell_{-1}\cM)=d^2(d-1)$ and $\Tr(\ell_1\cM)=d(d-1)(2d-1)(d^2-d+2)/12$, which gives Eq.~\eqref{eq:ace}. Finally, with $\avg{\tau^2}=\varepsilon^2\avg{T^2}$, $\gamma=\zeta/2$ and $d=N/2$,
\begin{equation}
\begin{aligned}
\varepsilon^2\avg{T^2}={}&\frac{N(N+2)(N+4)}{6\,\zeta^2}+\frac{N(N-1)(N-2)}{3}\\
&+\frac{N(N-1)(N-2)(N^2-2N+8)}{192}\,\zeta^2 ,
\end{aligned}
\end{equation}
and dividing the three terms by $T_K^2$, $T_KT_Z$, and $T_Z^2$ of Eq.~\eqref{eq:Tcorner}, we obtain the coefficients in Eq.~\eqref{eq:kappas}.

\bibliography{ref}

\end{document}